\pdfoutput=1
\documentclass[aps,prl,twocolumn,superscriptaddress,floatfix]{revtex4-2}

\usepackage{amsmath,amssymb}

\usepackage{amsfonts}
\usepackage{bm} 
\usepackage{bbm}
\usepackage{braket}
\usepackage{color}
\usepackage{comment}
\usepackage{dcolumn} 
\usepackage{dsfont}
\usepackage{enumerate}
\usepackage{epsfig}
\usepackage{esint}
\usepackage[T1]{fontenc}
\usepackage{framed}
\usepackage{gensymb}
\usepackage{graphicx} 
\usepackage{hyperref} 
\hypersetup{colorlinks=true,linkcolor=blue,filecolor=black,urlcolor=blue,citecolor=blue}
\usepackage{indentfirst}
\usepackage{lmodern}
\usepackage{mathrsfs}
\usepackage{mathtools}
\usepackage{psfrag}
\usepackage{pst-all}
\usepackage{xspace}
\usepackage{fontawesome5}
\usepackage[english]{babel}
\usepackage{times}
\usepackage{hyperref}
\usepackage{soul}
\usepackage{multirow}
\definecolor{orcidgreen}{RGB}{166,206,57}
\usepackage{microtype}
\usepackage{xcolor}
\usepackage{colortbl}
\usepackage{booktabs}
\usepackage[normalem]{ulem}

\newcommand{\orcidicon}[1]{%
  \href{https://orcid.org/#1}{\texorpdfstring{\textcolor{orcidgreen}{\faOrcid}}{\faOrcid}}%
}

\usepackage{times}
\usepackage{graphicx}
\usepackage{xcolor}
\usepackage{amsmath,amssymb}
\usepackage[normalem]{ulem}
\newcommand{\prlsec}[1]{\par\textit{#1}---\ignorespaces}

\begin{document}

\title{Probing phonon polariton nonlocality with X rays}

\author{Gonzalo \'Alvarez-P\'erez\ \orcidicon{0000-0002-4633-1898}}
\email[]{gonzalo.alvarezperez@iit.it}
\affiliation{Istituto Italiano di Tecnologia, Center for Biomolecular Nanotechnologies, Via Barsanti 14, 73010 Arnesano, Italy}
\author{Simone De Liberato\ \orcidicon{0000-0002-4851-2633}}
\email[]{simone.deliberato@cnr.it}
\affiliation{Istituto di Fotonica e Nanotecnologie, Consiglio Nazionale delle Ricerche (CNR), Piazza Leonardo da Vinci 32, Milano, 20133, Italy}
\date{\today}

\begin{abstract}
Phonon polaritons can confine infrared light to nanometric volumes, where ionic motion propagates from cell to cell and makes the optical response nonlocal. However, this nonlocality has so far been inferred only from optical spectra. Here, we propose to measure it directly by X-ray diffraction. A driven polariton imprints its pattern of ionic motion on the diffraction around a Bragg reflection. In a nanometric film nonlocality produces side lobes with more than half the intensity of the central peak, ten times the local value. We estimate that an X-ray free-electron laser can measure them in minutes.
\end{abstract}

\maketitle

\prlsec{Introduction}Phonon polaritons (PhPs), hybrids of infrared light and the optical vibrations of polar crystals, confine light far below the diffraction limit while inheriting the low loss of lattice vibrations~\cite{Caldwell15low,Gubbin_22_surface}, down to nanometric resonators, cavities, and membranes~\cite{gubbin_real-space_2016,HerzigSheinfux2024_high,Klein25_nanometer,He25_strongly,Galiffi24extreme,Zhou2026_Fundamental,kowalski25_ultraconfined}. They are usually described by a local dielectric function. Each unit cell then responds as an independent oscillator to the field at its own position, and the ionic displacement pattern follows the pattern of the field. This picture fails when a structure becomes as small as the distance an optical phonon propagates before it decays. Neighboring cells are then coupled: a displacement excited in one cell propagates to the next, and the response at a point depends on the field in a region around it. The response therefore becomes nonlocal~\cite{Monticone_25_nonlocality,Gubbin20_optical}.

In metals, nonlocality is carried by longitudinal plasma waves, which disperse toward higher frequencies and never resonate with surface plasmons. It is thus intrinsically an evanescent phenomenon confined to an \aa ngstr\"om-thin surface layer~\cite{Mortensen_21_mesoscopic,ciraci2012probing}. In polar crystals, in contrast, it is carried by longitudinal optical (LO) phonons, which disperse to lower frequency into the Reststrahlen band between the transverse optical (TO) frequency $\omega_T$ and the LO frequency $\omega_L$, where PhPs exist, leading to a nonlocal length of the order of the LO propagation length, about $10$~nm in SiC against $1$~\AA\ in gold~\cite{Gubbin20_optical}. Polar nanostructures with dimensions smaller than this length then become resonators for LO phonons, whose standing waves hybridize with their transverse, optically active surface polaritons into longitudinal--transverse polaritons (LTPs)~\cite{Gubbin2019_Hybrid,gubbin22_Quantum}. This nonlocality has been predicted to enable functionalities absent from a local crystal, such as electrically driven mid-infrared emission~\cite{Gubbin2023_electrical,Gubbin_24_Nonequilibrium} and nonlinear processes forbidden by centrosymmetry~\cite{AlvarezPerez26_nonlocal}.

The experimental evidence for nonlocality, however, remains indirect. The longitudinal part of the mode reaches the far field, or the near field of scanning probes~\cite{chen19modern}, only through its admixture with transverse modes, and optics registers it as small shifts, broadenings and anticrossings~\cite{Ratchford2019_Controlling,Wu26_nonlocal}, while the spatial pattern of ionic motion is only surmised~\cite{Trallero92_analysis}. In this work we ask whether this pattern can be measured directly.

\begin{figure}[t]
\includegraphics[width=\columnwidth]{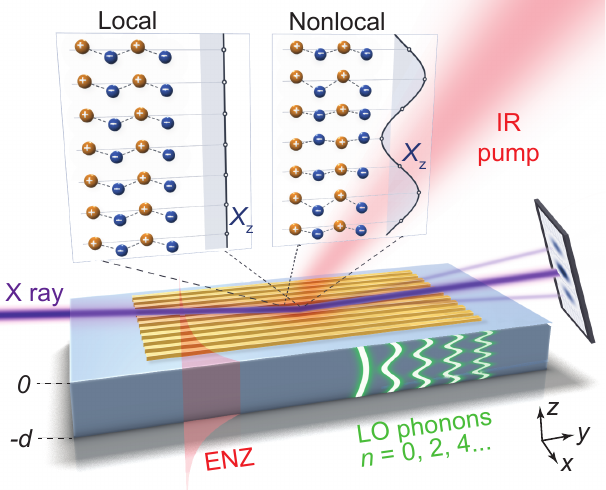}
\caption{\textbf{X-ray diffraction from a driven phonon polariton.} A grating (gold) on a polar film ($-d<z<0$) couples a far-field mid-infrared pump (red) to a PhP. X rays (violet) delayed with respect to the pump, are reflected by the lattice planes parallel to the film, specularly and into weaker satellites, onto an area detector (right). Front face: the transverse ENZ field (red) uniform across the film, and the standing waves of the even confined LO phonons (green). Insets: relative displacement of the two sublattices in seven atomic rows and its normal component $X_z$, at equal root-mean-square (RMS) amplitude, for the local ENZ mode, uniform, and the lower LTP branch, which vanishes at the interfaces. The local motion is uniform; the nonlocal one vanishes at the interfaces and its shape can be measured by the X-ray detector. Displacements are exaggerated, the claddings are not shown, and angles and grating period are not to scale.}
\label{fig:schematics}
\end{figure}

Hard X rays are scattered by the electrons bound to the ions, and in a crystal the scattered waves add in phase only when the momentum transfer equals a reciprocal lattice vector, which produces the Bragg reflections~\cite{ashcroft1976solid}. Displacing an ion shifts the phase of the wave it scatters, so a lattice that vibrates with a spatial pattern phase modulates the X rays and acquires sidebands, as a phase-modulated radio carrier does: satellites of each Bragg reflection, offset by the wavevector of the motion. Time-resolved diffraction already follows coherent phonons in this way~\cite{Lindenberg00_time,SokolowskiTinten03_femtosecond,Bargheer04_coherent,Trigo13_fourier,Kozina17_heterodyne,Kozina19_terahertz,Huang24_nanometer}, including the uniform ionic motion of a bulk PhP~\cite{Cavalleri06_tracking}.

Here we show that X-ray diffraction measures the ionic motion of a nonlocal PhP directly, in the pump--probe experiment sketched in Fig.~\ref{fig:schematics}. In a nanometric film the LO phonons form standing waves, which a mid-infrared pump excites coherently through the LTPs. They move the diffracted intensity from the center of the pump-induced satellite to side lobes along the film normal, which reach more than half the intensity of the central peak, against $4.5\%$ for a local film. Their weight relative to the center identifies nonlocality and gives the velocity of the LO phonons. For reasonable pump intensities an X-ray free-electron laser can measure this ratio in minutes.

\prlsec{X-ray diffraction from coherently driven phonons}In the kinematic approximation, appropriate for thin films, each X-ray photon is scattered at most once and the waves scattered by all ions add coherently. For ions $j$ at basis positions $\mathbf d_j$ in Bravais cells $\mathbf R$, displaced by $\mathbf u_j(\mathbf R,t)$, the amplitude at momentum transfer $\mathbf Q=\mathbf k_{\rm f}-\mathbf k_{\rm i}$, with $\mathbf k_{\rm i}$ and $\mathbf k_{\rm f}$ the incident and scattered X-ray wavevectors, is
\begin{equation}
F(\mathbf Q,t)=\sum_{\mathbf R,j}f_j(\mathbf Q)
 e^{i\mathbf Q\cdot[\mathbf R+\mathbf d_j+\mathbf u_j(\mathbf R,t)]},
\label{eq:total_scattering}
\end{equation}
where $f_j$ is the atomic form factor~\cite{ashcroft1976solid}.
For a homogeneous displacement $\mathbf u_j(\mathbf R,t)=\mathbf u_j(\mathbf R',t)$ $\forall\, \mathbf{R,R'}$, the lattice sum selects the reciprocal lattice vectors $\mathbf G$. Mechanical oscillations then only modulate the intensity of the Bragg reflection over the optical period, an effect used to detect zone-center coherent phonons~\cite{SokolowskiTinten03_femtosecond,Fritz07_ultrafast,Nakamura08_coherent}.
When a pump drives the lattice coherently, causing a spatial modulation of the mechanical oscillation $\mathbf u_j(\mathbf R,t)=\mathrm{Re}[\mathbf u_j(\mathbf R)e^{-i\omega t}]$, to first order in the small phase $\mathbf Q\cdot\mathbf u_j$ the driven lattice scatters
\begin{align}
F_1&=\frac{i}{2}\left[\mathcal A(\mathbf p)e^{-i\omega t}
+\mathcal A_{\rm c}(\mathbf p)e^{i\omega t}\right],\nonumber\\
\mathcal A(\mathbf p)&=\sum_j f_j(\mathbf Q)e^{i\mathbf Q\cdot\mathbf d_j}\,
 \mathbf Q\cdot\widetilde{\mathbf u}_j(\mathbf p),
\label{eq:real_scattering}
\end{align}
where $\mathbf p=\mathbf Q-\mathbf G$ is the offset from the nearest Bragg vector, $\widetilde{\mathbf u}_j(\mathbf p)=\sum_{\mathbf R}\mathbf u_j(\mathbf R)e^{i\mathbf p\cdot\mathbf R}$ is the Fourier transform of the displacement over the illuminated crystal, and $\mathcal A_{\rm c}$ is $\mathcal A$ with $\widetilde{\mathbf u}_j(-\mathbf p)^*$. The two terms are sidebands, shifted by one quantum of lattice motion both in energy and in momentum, and thus remain detectable in a signal averaged over the optical cycle of the pump. With optical phonon energies $\hbar\omega\sim 0.1$~eV, even a monochromatized X-ray beam, with a bandwidth of about $1$~eV at $10$~keV, does not resolve the energy shift, so the measurement is not energy resolved. The momentum shift instead changes the scattering angle, which an area detector far from the sample can in principle resolve.
Averaging over the optical cycle leaves a stationary intensity
\begin{equation}
I(\mathbf p)=\tfrac14\left(|\mathcal A(\mathbf p)|^2+|\mathcal A_{\rm c}(\mathbf p)|^2\right).
\label{eq:cycle_scattering}
\end{equation}
All quantities in Eqs.~\eqref{eq:total_scattering}--\eqref{eq:cycle_scattering} are expressed in electron units, i.e., relative to the scattering of a single free electron.
Equation~\eqref{eq:cycle_scattering} contains the whole X-ray readout of the lattice motion. The intensity at $\mathbf Q=\mathbf G+\mathbf p$ measures the Fourier component of the displacement at wavevector $\mathbf p$, projected on $\mathbf Q$: a map around a Bragg reflection is a map of the spatial spectrum of the lattice motion, and only motion along $\mathbf Q$ contributes. A plane wave of wavevector $\mathbf q$, for instance, produces satellites at $\mathbf G\mp\mathbf q$. Thermal phonons produce a signal of the same kind, thermal diffuse scattering, but with a random, broadband spectrum, whereas a spatially varying, coherently driven mode imprints its own spatial profile.

\prlsec{Dielectric nonlocality probed by X-rays}In a local lattice each cell is an independent oscillator. The relative displacement $\mathbf X$ of the two sublattices follows the electric field $\mathbf E$ at the same point, $\mathbf X=(\mu/\rho)\,\mathbf E/[\omega_T^2-\omega(\omega+i\gamma)]$, with  $\gamma$ the damping rate, and $\mu$ and $\rho$ the effective charge and reduced-mass densities.
Nonlocality, allowing for mechanical energy transport, adds spatial derivatives to the oscillator. In the continuum model of a polar lattice~\cite{Gubbin20_optical,gubbin22_Quantum},
\begin{equation}
\left[ \omega_T^2 - \omega(\omega + i\gamma) + \beta_L^2 \nabla(\nabla \cdot)
- \beta_T^2 \nabla \times \nabla \times \right] \mathbf{X} = \frac{\mu}{\rho}\,\mathbf{E},
\label{eq:eom}
\end{equation}
where $\beta_L$ and $\beta_T$ are effective velocities for the LO and TO modes, obtained from the quadratic approximation of the phonon dispersions around the zone center. In a nonlocal description the ionic displacement is thus an independent degree of freedom, with its own wavevector and spatial profile, in general different from those of the exciting electric field. Maxwell's boundary conditions then no longer completely determine the problem and an additional boundary condition (ABC) on $\mathbf X$ is needed. This is standard in nonlocal optics, where an ABC closes the hydrodynamic model of metals~\cite{ciraci_hydrodynamic_2013,Mortensen2014_generalized} and the continuum models of confined optical phonons~\cite{Trallero92_analysis,Gubbin20_optical} and excitons~\cite{Pekar1957,kavokin_microcavities_2017}. Following Refs.~\cite{Gubbin20_optical,gubbin22_Quantum}, we neglect the TO dispersion, $\beta_T=0$, since TO phonons do not propagate in the Reststrahlen band, and use the ABC $X_z=0$, which pins the normal relative displacement at the interface. The ABC couples longitudinal and transverse degrees of freedom at the interface, and the resulting nonlocal effects decay into the bulk. They are thus mainly relevant within a phonon propagation length from the surface, $l_{\rm ph}\sim10$~nm in SiC~\cite{Gubbin21_impact,gubbin22_Quantum}, although effects on the linewidth could be observable on scales one order of magnitude larger~\cite{Gubbin20_optical}.
For X-ray detection a bulk sample is therefore unfavorable: the nonlocal signal, confined to the first few nanometers below the surface, would sit beside a Bragg reflection that builds up over an extinction depth of about a micrometer~\cite{Batterman1964} and saturates near unit reflectivity.

\prlsec{Probing nonlocality in a thin dielectric film by X-ray diffraction}We therefore focus on a film of thickness $d<l_{\rm ph}$, where the signal and the Bragg reflection originate from the same few nanometers. In this regime the film acts as a Fabry--P\'erot resonator for the LO phonons, holding standing waves
\begin{equation}
q_{z,n}=\frac{(n+1)\pi}{d},\qquad
\omega_{n}^2=\omega_L^2-\beta_L^2q_{z,n}^2,
\label{eq:LO_ladder}
\end{equation}
with $n\geq0$ the number of nodes inside the film. In Eq.~\eqref{eq:LO_ladder} we neglected the in-plane dispersion, as the in-plane wavevectors that a grating can supply are negligible when compared to $q_{z,n}$~\cite{Greffet02_coherent,Kohlmann22_second}.
Thin dielectric films also support transverse epsilon-near-zero (ENZ) modes, originating from the hybridization of the PhPs of the two interfaces, with a field normal to the film and nearly uniform across it, at a frequency $\omega_{{\rm ENZ},k}$ close to the LO frequency, where the permittivity vanishes, and decreasing almost linearly with the in-plane wavevector $k$~\cite{Passler2018}.

\begin{figure}[t]
\includegraphics[width=\columnwidth]{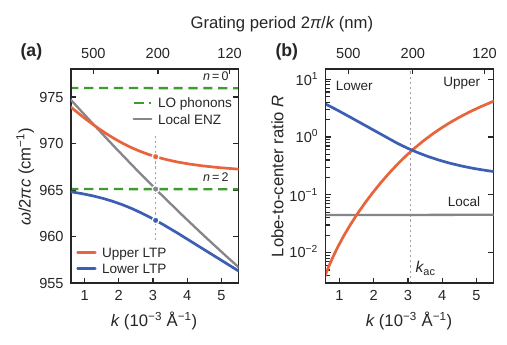}
\caption{\textbf{Tuning across the anticrossing.} (a) Eigenfrequencies of the lower (blue) and upper (orange) LTP branches against the in-plane wavevector $k$ supplied by a grating of period $2\pi/k$ (top axis), with the local ENZ mode (gray) and the bare $n=0$ and $n=2$ LO frequencies $\omega_0$ and $\omega_2$, Eq.~\eqref{eq:LO_ladder} (green dashed). (b) Lobe-to-center ratio $R$, Eq.~\eqref{eq:R}, at $\mathbf p_\parallel=-\mathbf k$ for the two branches at equal RMS displacement and for the local film. Dotted line: $k_{\rm ac}$.}
\label{fig:kdispersion}
\end{figure}

The even LO modes share the symmetry of the ENZ mode and couple to it with strength~\cite{gubbin22_Quantum}
\begin{equation}
\Lambda_{n,k}=\sqrt{\frac{\omega_L^2-\omega_{{\rm ENZ},k}^2}{\omega_{{\rm ENZ},k}\,\omega_n}\,\frac{8\beta_L^2}{d^2}},
\label{eq:coupling}
\end{equation}
which at resonance, $\omega_{{\rm ENZ},k}=\omega_n$, is the splitting between the two polariton branches, twice the vacuum Rabi frequency. We specialize to a film of 3C-SiC, a well-characterized PhP material~\cite{Caldwell15low,Gubbin17_theory,gubbin22_Quantum}, of thickness $d=5$~nm, and to the $n=2$ confined LO phonon, the lowest one whose splitting clearly exceeds the linewidth, since the coupling grows as $n+1$. It is resonant with the ENZ mode at $k_{\rm ac}\approx 3\times10^{-3}$~\AA$^{-1}$, corresponding to a grating period of around $200$~nm, where Eq.~\eqref{eq:coupling} gives a splitting of about $7$~cm$^{-1}$, larger than the linewidth $\gamma=2$~cm$^{-1}$ of high-quality crystals. Higher-order modes can be used for lower-quality crystals.
The film is then in the strong-coupling regime and hosts two LTP branches at $962$ and $969$~cm$^{-1}$. The dispersions, obtained from the nonlocal dispersion relation of the trilayer from Ref.~\cite{gubbin22_Quantum}, are shown in Fig.~\ref{fig:kdispersion}(a). The parameters, the dispersion relation and a Hopfield model that reproduces it near the anticrossing are given in the End Matter.

\prlsec{X-ray diffraction from an LTP in a nanometric film}Figure~\ref{fig:schematics} shows the system and the measurement we consider. A 3C-SiC film of thickness $d=5$~nm lies between phonon-inactive claddings of refractive index $2.6$, the trilayer of Ref.~\cite{gubbin22_Quantum}, with $\hat{\mathbf z}\parallel[111]$ normal to the interfaces. A grating on top couples a far-field mid-infrared pump to the polariton, which propagates along $\hat{\mathbf x}$ with in-plane wavevector $k\approx k_{\rm ac}$. A hard X-ray pulse, delayed with respect to the pump and incident in the $yz$ plane, is reflected specularly by the $(111)$ planes at the Bragg angle $\theta$, and an area detector far from the sample records the reflected X rays. The static film produces the specular reflection, and the driven PhP adds satellites displaced from it by $k$. For hard X rays of $10$~keV the wavevector is $k_{\rm X}\approx5$~\AA$^{-1}$, three orders of magnitude larger than $k_{\rm ac}$, so that the satellites are deflected by $k_{\rm ac}/k_{\rm X}\approx 0.6$~mrad. We take the X rays TE polarized, with their electric field along $\hat{\mathbf x}$, normal to the scattering plane, so that the polarization factor of Thomson scattering equals one. Other polarizations would multiply all scattered intensities, including Eq.~\eqref{eq:etaX} below, by a factor that we do not include here. For a given polarization, this factor varies between the center and the lobes only through the scattering angle, which differs by about $2^\circ$, so that it changes the lobe-to-center ratio introduced below by less than $2\%$.

The two sublattices share the relative displacement $\mathbf X(z)e^{ikx}$ at fixed center of mass, $\mathbf u_j=s_j\mathbf X$, with $s_{\rm C}=m_r/M_{\rm C}$, $s_{\rm Si}=-m_r/M_{\rm Si}$, $M_j$ the ionic masses and $m_r$ their reduced mass. Because $\mathbf X$ varies slowly on the scale of a unit cell, Eq.~\eqref{eq:real_scattering} becomes
\begin{equation}
\mathcal A(\mathbf p)\simeq\frac{\mathcal B(\mathbf Q)}{v_c}\,
\widetilde W(\mathbf p_\parallel+\mathbf k)\,(G+p_z)\,\widetilde X_z(p_z),
\label{eq:thinfilm_Xray_formfactor}
\end{equation}
with $\mathcal B(\mathbf Q)=\sum_j s_jf_j(\mathbf Q)e^{i\mathbf G\cdot\mathbf d_j}$ a readout factor, $v_c$ the primitive-cell volume, $\widetilde W$ the in-plane transform of the X-ray footprint, and $\widetilde X_z(p_z)=\int_{-d}^{0}dz\,X_z(z)e^{ip_zz}$ the Fourier transform of the normal displacement across the film. Because $\mathbf Q$ is nearly normal to the film, only the normal displacement contributes, which comprises the uniform ENZ motion and the LO standing waves. The signal thus appears at $\mathbf p_\parallel=\mp\mathbf k$, displaced from the static Bragg reflection, with a profile along $p_z$ set by $\widetilde X_z$.

The fraction of scattered photons follows from the kinematic reflectivity of a thin layer~\cite{AlsNielsen2011}: a slab of thickness $d$ reflects a fraction $r_e\lambda\,n_e\,d/\sin\theta$ of the incident amplitude of wavelength $\lambda$, with $r_e$ the classical electron radius and $n_e$ the Fourier component of the electron density at the momentum transfer, $n_e=S_G/v_c$ for the static crystal, with $S_G=\sum_jf_je^{i\mathbf G\cdot\mathbf d_j}$ the structure factor. By Eq.~\eqref{eq:thinfilm_Xray_formfactor}, each sideband of the driven motion contributes $\delta n_e(z)=\mathcal B(\mathbf Q)\,Q_zX_z(z)/2v_c$. Since $\lambda Q_z/2\sin\theta=2\pi$ in the specular geometry, the fraction of incident X-ray photons scattered into one satellite is
\begin{equation}
\eta_{\rm X}(p_z)=(2\pi r_e)^2\,|\mathcal B(\mathbf Q)|^2\,\frac{|\widetilde X_z(p_z)|^2}{v_c^2},
\label{eq:etaX}
\end{equation}
independent of the footprint. Two elements then allow us to observe the nonlocality: the shape of the signal along $p_z$ and its dependence on the mid-infrared pump frequency.

\begin{figure}[t]
\includegraphics[width=\columnwidth]{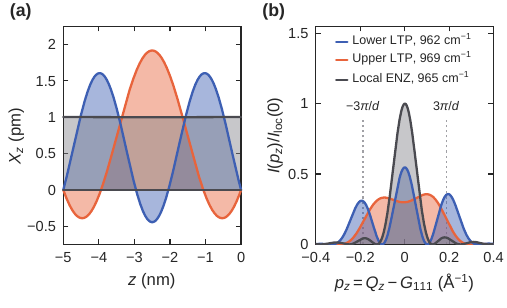}
\caption{\textbf{Diffraction fingerprint of the 5-nm 3C-SiC film} at $k=k_{\rm ac}$. (a) Normal relative displacement $X_z$ across the film for the lower (blue, $962$~cm$^{-1}$) and upper (orange, $969$~cm$^{-1}$) LTP branches of the nonlocal film with pinned interfaces, and for the ENZ mode of the local film (gray, $965$~cm$^{-1}$), at equal RMS amplitude $X_0=1$~pm. (b) Cycle-averaged intensity $I(p_z)$, Eq.~\eqref{eq:cycle_scattering}, at $\mathbf p_\parallel=-\mathbf k_{\rm ac}$, normalized to the central intensity of the local mode. The dotted lines mark $p_z=\pm3\pi/d$.}
\label{fig:satellites_slab}
\end{figure}

A local lattice follows the ENZ field, so its displacement is uniform inside the film and zero outside [Fig.~\ref{fig:satellites_slab}(a), gray]. Its Fourier transform is the thickness fringe $\widetilde X_z(p_z)\propto \sin(p_zd/2)/(p_zd/2)$, the diffraction profile of a uniform layer of thickness $d$, and the lobe-to-center ratio
\begin{equation}
R=\frac{I(p_0)+I(-p_0)}{2I(0)},\qquad p_0=\frac{3\pi}{d},
\label{eq:R}
\end{equation}
evaluated at the wavevector $p_0=q_{z,2}$ of the $n=2$ standing wave, equals $(2/3\pi)^2=0.045$, a number fixed by geometry alone [Fig.~\ref{fig:satellites_slab}(b), gray]. The local film thus produces satellites at the grating wavevector, but along $p_z$ their profile is this thickness fringe, whatever the pump frequency.

In the nonlocal film the ABC pins the normal motion at both interfaces, and each branch adds to the uniform ENZ motion an LO standing wave that cancels it there,
\begin{equation}
X_z(z)\propto 1-\frac{\cos q_z(z+d/2)}{\cos(q_zd/2)},
\label{eq:profile_closed}
\end{equation}
with $q_z=(\omega_L^2-\omega^2)^{1/2}/\beta_L$ the LO wavevector at the mode frequency $\omega$. At $k=k_{\rm ac}$, $q_z=0.213$~\AA$^{-1}$ for the lower branch and $0.160$~\AA$^{-1}$ for the upper one, on either side of $q_{z,2}=0.189$~\AA$^{-1}$, and $R=0.61$ and $0.56$, an order of magnitude above the local value [Fig.~\ref{fig:satellites_slab}(b)]. 
The profile is thus an image of the ABC itself. A stress-free interface is already satisfied by the uniform motion and returns the local value of $R$, so the measurement discriminates between ABCs that optical spectra distinguish only through small frequency shifts. Pinning is the rigid-barrier limit of the continuum model, a good approximation when the optical phonons of the two materials are far apart in frequency, as in GaAs/AlAs, where it agrees with microscopic calculations and Raman data~\cite{Trallero92_analysis}.

As a ratio within one diffraction cut, $R$ requires no knowledge of the displacement amplitude, and the measurement compares the shape of the signal along $p_z$, not its intensity with that of the Bragg reflection. Nor does it require fine tuning of the grating period: both branches exceed the local ratio at least fivefold within $\pm20\%$ of $k_{\rm ac}$ [Fig.~\ref{fig:kdispersion}(b)].
The contrast does not rely on strong coupling: Eq.~\eqref{eq:profile_closed} holds at any pump frequency and damping, with a complex $q_z$, because the ABC always superposes an LO wave on the uniform ENZ motion. Losses only smooth the dependence of $R$ on frequency: for $\gamma=8$~cm$^{-1}$, where the two branches have merged, $R\approx0.4$ between 962 and 966~cm$^{-1}$, still eight times the local value. Because the profile depends mainly on $q_zd$, at 962~cm$^{-1}$ a $5\%$ decrease or increase of $\beta_L$ moves $R$ to 0.39 or 0.97, and so does a thickness step of one SiC bilayer. A fit of the profiles of the two branches, at frequencies $\omega_\pm$, gives the LO phonon velocity, $\beta_L^2=(\omega_+^2-\omega_-^2)/(q_{z,-}^2-q_{z,+}^2)$, without knowledge of $\omega_L$ in the film, whereas nonlocal polaritonics has so far taken it from calculated dispersions or fits~\cite{Gubbin20_optical,gubbin22_Quantum}.

\prlsec{Experimental requirements}The signal is stationary over the optical cycle and decays over the LTP lifetime, $1/\gamma=2.7$~ps for $\gamma=2$~cm$^{-1}$, so picosecond synchronization between the X-ray source and the mid-infrared pump suffices.
For the $(111)$ reflection of 3C-SiC and an RMS displacement amplitude across the film $X_0=1$~pm [Fig.~\ref{fig:satellites_slab}(a)], Eq.~\eqref{eq:etaX} gives $\eta_{\rm X}\sim 10^{-10}$ on each lobe of the two LTP branches. A modern  hard-X-ray free-electron laser~\cite{Decking2020} emits of the order of $10^{12}$ photons per pulse, which focused to $100\times100~\mu$m$^2$ would potentially overheat the sample. Still even an attenuated pulse of $10^{10}$ photons per pulse, would leave a signal photons per pulse in each lobe, so that a few minutes at the conservative $100$~Hz rate, would allow to determine $R$ to a few percent. These estimates are detailed in the End Matter.

For a pump pulse of duration of at least a few picoseconds $\tau\gtrsim1/\gamma$, the mode reaches steady state.
Introducing the coupling efficiency $\eta_g$ of the mid-infrared grating, the power energy balance takes the form $\eta_g I_{\rm mir}=\gamma U$, with $I_{\rm mir}$ the incident mid-infrared intensity and $U=\tfrac12\rho\,\omega^2X_0^2\,d$ the cycle-averaged energy of the mode per unit area. In 3C-SiC, considering $X_0=1$~pm, a few picoseconds pulse $\tau\gamma\sim 1$, a limited efficiency $\eta_g=0.01$, and an X-ray footprint $100\times100~\mu$m$^2$, this leads to an energy per pulse of order $0.1~\mu$J, well within reach of optical parametric amplifiers and difference-frequency sources synchronized to X-ray free-electron lasers. Available sources do not appear thus to be a limiting factor in the observability of the effects we described.

The intensity of the sideband we want to measure is weaker than the static Bragg peak by $|\delta n_e/n_e|^2=|\mathcal B\,Q_zX_0/2S_G|^2\sim10^{-5}$ for $X_0=1$~pm.
We already estimated the angular distance between them of about $0.6$~mrad, large enough to be resolved by a detector one meter away, but it also represents an upper bound on the acceptable mosaic spread in order for the signal not to be swamped in the in-plane tail of the static reflection. Bulk 3C-SiC meets it comfortably~\cite{Jokubavicius2014,Wang2024}, while thin films grown directly on Si do not due to lattice mismatch and island nucleation~\cite{Portail2022,Myronov2024}. A suitable sample should inherit the quality of a bulk crystal, for instance by thinning or layer transfer. 
Another problem is the scattering of the X-ray by the gold mid-infrared grating, which overlaps with the sideband. One possible solution is to have the mid-infrared and X-ray beams incident on opposite sides of the sample, using a standing membrane or burying the grating.
In any case, a differential measurement recording frames with and without the pump, would allow to strongly increase the signal-to-noise ratio even in the presence of static scattering from mosaicity, grating or other spurious scattering as grating-induced stress, at the cost of an increase in measurement time.

\prlsec{Conclusions}We have shown that X-ray diffraction can directly read out the spatial pattern of ionic motion that defines optical nonlocality. A coherently driven polariton imprints the Fourier transform of its displacement on the diffraction around a Bragg reflection, at an in-plane offset set by the grating. In a nanometric film, the pinning of the ionic motion at the interfaces turns the uniform response of a local lattice into a longitudinal standing wave, which moves the diffracted weight from the center to side lobes. The lobe-to-center ratio $R$ then changes by an order of magnitude between local and nonlocal responses, requires no knowledge of the displacement amplitude, and its dependence on the phonon wavevector turns the measured profile into a measurement of the LO phonon velocity $\beta_L$. With mid-infrared pulses of a fraction of a microjoule and the pulse energies and repetition rates of current X-ray free-electron lasers, the signal can be collected in minutes. Beyond the case of 3C-SiC considered here, the same approach applies to any polar nanostructure in which longitudinal phonons are confined, including hyperbolic and van der Waals crystals, and it opens a route to resolve, with picosecond and nanometric resolution, how electromagnetic and mechanical energy are exchanged at the extreme confinement scales of nanophotonics.

\prlsec{Acknowledgments}G.~\'A.-P. acknowledges support from the European Union (Marie Sk\l{}odowska-Curie Actions, grant agreement No.~101209198).

\prlsec{Author contributions}S.D.L. conceived the study. Both authors performed the calculations and wrote the paper.

\prlsec{Data availability}The data that support the findings of this article are available from the authors upon reasonable request.

\prlsec{AI use disclosure}The authors used ChatGPT (version Astra 6.3) and Claude (Opus 5.5 and Fable 5.2) to assist with text and graphic editing, coding, and checking the consistency of numerical results, derivations, and scientific discussion. The authors directed each use, evaluated all AI-generated suggestions independently, and take full responsibility for the accuracy and integrity of the work.

\bibliographystyle{apsrev4-2}
\bibliography{refs_xrays}


\section*{End Matter}
\setcounter{equation}{0}
\renewcommand{\theequation}{E\arabic{equation}}

\prlsec{3C-SiC parameters}We use $\omega_T/2\pi c=797.0$~cm$^{-1}$, $\omega_L/2\pi c=977.3$~cm$^{-1}$, $\gamma/2\pi c=2$~cm$^{-1}$, $\epsilon_\infty=6.49$, $\beta_L=15.39\times10^5$~cm\,s$^{-1}$ and $\beta_T=0$~\cite{gubbin22_Quantum}, and the cubic lattice constant $a=4.36$~\AA, so that $v_c=a^3/4$ and $G=2\sqrt3\,\pi/a=2.50$~\AA$^{-1}$ for the $(111)$ reflection. The claddings have $\epsilon_1=6.76$, the square of their refractive index $2.6$. The reduced-mass density is $\rho=4m_r/a^3=674$~kg\,m$^{-3}$, and the effective charge density follows from $\omega_L^2=\omega_T^2+\mu^2/(\rho\epsilon_0\epsilon_\infty)$~\cite{Gubbin20_optical}. For $10$-keV X rays, $\lambda=1.24$~\AA\ and $\theta=14.3^\circ$. With independent-atom form factors $f_{\rm Si}=9.7$ and $f_{\rm C}=3.6$ at $\mathbf G_{111}$, the two sublattices scatter in quadrature, so that $|S_G|^2=f_{\rm Si}^2+f_{\rm C}^2=107$ and $|\mathcal B|^2/|S_G|^2=0.14$.

\prlsec{Dispersion and Hopfield model}The modes of the trilayer that are symmetric about the midplane of the film are the roots of~\cite{gubbin22_Quantum}
\begin{equation}
\tanh\frac{\alpha_2d}{2}+\frac{\alpha_1\epsilon_2}{\alpha_2\epsilon_1}+\tanh\frac{\xi d}{2}\left(\frac{\epsilon_2}{\epsilon_\infty}-1\right)\frac{k^2}{\xi\alpha_2}=0,
\label{eq:EM_dispersion}
\end{equation}
with $\epsilon_2=\epsilon_\infty[\omega_L^2-\omega(\omega+i\gamma)]/[\omega_T^2-\omega(\omega+i\gamma)]$ the local permittivity of the film, $\alpha_i^2=k^2-\epsilon_i\omega^2/c^2$ the out-of-plane decay constants of the transverse field in the claddings ($i=1$) and in the film ($i=2$), and $\xi^2=[\omega(\omega+i\gamma)-\omega_L^2]/\beta_L^2+k^2$ the out-of-plane wavevector of the LO field. Without its last term, Eq.~\eqref{eq:EM_dispersion} gives the ENZ mode of the local film. For $kd\ll1$ and $k\gg\omega/c$, $\alpha_1\simeq\alpha_2\simeq k$ and, neglecting losses,
\begin{equation}
\omega_{{\rm ENZ},k}^2\simeq\frac{\omega_L^2+\kappa_k\omega_T^2}{1+\kappa_k},\qquad \kappa_k=\frac{\epsilon_1}{\epsilon_\infty}\tanh\frac{kd}{2},
\label{eq:EM_ENZ}
\end{equation}
which decreases linearly from $\omega_L$ at small $k$ and gives $965.1$~cm$^{-1}$ at $k_{\rm ac}=3.08\times10^{-3}$~\AA$^{-1}$, as the full local relation does. Near the anticrossing the LTPs follow from a Hopfield model in which the ENZ mode couples to the $n=2$ LO standing wave of Eq.~\eqref{eq:LO_ladder} with the strength $\Lambda_{2,k}$ of Eq.~\eqref{eq:coupling}. In the rotating-wave approximation its eigenfrequencies are
\begin{equation}
\omega_{\pm,k}=\frac{\omega_{{\rm ENZ},k}+\omega_2}{2}\pm\frac12\sqrt{(\omega_{{\rm ENZ},k}-\omega_2)^2+\Lambda_{2,k}^2}.
\label{eq:EM_hopfield}
\end{equation}
At $k_{\rm ac}$, Eq.~\eqref{eq:coupling} gives $\Lambda_{2,k}/2\pi c=7.4$~cm$^{-1}$, and Eq.~\eqref{eq:EM_hopfield} places the branches at $961.4$ and $968.8$~cm$^{-1}$, within $0.4$~cm$^{-1}$ of the roots of Eq.~\eqref{eq:EM_dispersion}, $961.7$ and $968.6$~cm$^{-1}$.

\prlsec{Sensitivity estimates}With $X_0=1$~pm and the profiles of Eq.~\eqref{eq:profile_closed}, and neglecting the dependence of $\mathcal B$ on $p_z$, Eq.~\eqref{eq:etaX} gives $\eta_{\rm X}=1.5\times10^{-10}$ at the center and $8.8\times10^{-11}$ at each lobe of the lower branch, $7.8\times10^{-11}$ and $4.6\times10^{-11}$ for the upper branch, and $2.7\times10^{-10}$ at the center of the local mode. An attenuated free-electron-laser pulse of $10^{10}$ photons thus places about $1.5$ photons at the center and $0.9$ in each lobe of the lower branch. Without background, the shot-noise error of the lobe-to-center ratio is $\delta R/R=(1/N_0+1/N_{\rm lobes})^{1/2}$, with $N_0$ and $N_{\rm lobes}$ the counts at the center and in both lobes, so that about $1.4\times10^3$ pump-on pulses at each setting determine $R$ to $3\%$. With as many pump-off pulses as reference, the three settings take about $8\times10^3$ pulses, under $1.5$~min at $100$~Hz. The pump-off frames remove the mean of a pump-independent background but not its shot noise, which multiplies the number of pulses by $1+2B/S$ for a background of $B$ photons per pulse at a setting with signal $S$. The sideband is weaker than the static Bragg reflection by $|\mathcal B|^2(GX_0)^2/4|S_G|^2=2.1\times10^{-5}$ for a uniform displacement of $1$~pm, so the static reflection must place less than this fraction of its intensity at the angular offset $k_{\rm ac}/k_{\rm X}=0.6$~mrad of the signal.

For a pump pulse longer than $1/\gamma=2.7$~ps the mode reaches steady state, and the energy balance $\eta_gI_{\rm mir}=\gamma U$, with $U=\tfrac12\rho\,\omega^2X_0^2d$, gives at $962$~cm$^{-1}$ and $X_0=1$~pm $U=5.5~\mu$J\,cm$^{-2}$ and, for $\eta_g=0.01$, $I_{\rm mir}=2.1\times10^8$~W\,cm$^{-2}$. Over $\tau=1/\gamma$ and a $100\times100~\mu$m$^2$ spot, the pump energy per pulse is $0.06~\mu$J.

\end{document}